\documentclass[runningheads]{llncs}
\usepackage[T1]{fontenc}
\usepackage{newtxtext}
\usepackage{amsmath}
\usepackage[varvw]{newtxmath}
\usepackage{microtype}
\usepackage{graphicx}
\usepackage{booktabs}

\newcommand{\ctop}{CTO}
\newcommand{\nr}{NeuRadon}
\newcommand{\vct}[1]{\boldsymbol{#1}}

\begin{document}
\title{NeuRadon: A Three-Stage Neural Operator for Multi-Geometry Sparse-View CT Reconstruction}
\titlerunning{NeuRadon for Multi-Geometry Sparse-View CT}
\ifdefined\miccaireview
  \author{Paper ID: XXXX}
  \authorrunning{Anonymized Author et al.}
  \institute{Anonymized Authors \\
      \email{email@anonymized.com}}
\else
  \author{Hao Wang\inst{1} \and Song Hou\inst{1} \and Zhaoying Bian\inst{1} \and
  Jianhua Ma\inst{2} \and Dong Zeng\inst{1}}
  \authorrunning{H. Wang et al.}
  \institute{School of Biomedical Engineering, Southern Medical University, Guangzhou 510515, China
  \and School of Life Science and Technology, Xi'an Jiaotong University, Xi'an 710049, China}
\fi
\maketitle

\begin{abstract}
A central challenge in sparse-view computed tomography (CT) reconstruction is combining learned artifact reduction with the geometric adaptability of analytic filtered backprojection across diverse angular sampling rates, detector arrays, fields of view, and image matrix sizes. Existing dual-domain networks and neural operators typically collapse multichannel sinogram representations into a single-channel sinogram prior to a fixed analytic backprojection step, creating an information bottleneck between the projection and image domains. We propose \nr{}, a three-stage neural operator for two-dimensional parallel-beam CT that extends operator learning directly to the backprojection step. Conditioned on a shared continuous representation of the scanning geometry, the projection-domain operator integrates adaptive ramp filtering, Fourier spectral mixing along the detector array, and local angular integration weighted by periodic quadrature to produce both filtered projections and multichannel sinogram features. At the core of \nr{}, a geometry-conditioned backprojection operator combines analytic scalar backprojection with continuous multichannel feature aggregation over a local physical detector window, where exact ray equations determine the sampling coordinates and a low-rank Gaussian basis kernel weights neighboring sinogram features prior to angular summation. The image-domain operator then fuses the initial backprojected image, the backprojected feature maps, and a pixelwise angular coverage map via global spectral mixing and physically scaled spatial finite differences to estimate a residual refinement. Jointly trained with a single set of weights on LDCT, LoDoPaB-CT, and Mayo, \nr{} consistently outperforms filtered backprojection and the Computed Tomography Neural Operator across all training geometries and generalizes directly to the unseen DeepLesion scanning geometry without fine-tuning, raising peak signal-to-noise ratio from \(38.82\,\mathrm{dB}\) to \(44.05\,\mathrm{dB}\), an improvement of \(5.23\,\mathrm{dB}\), and reducing root mean square error from \(35.96\,\mathrm{HU}\) to \(19.49\,\mathrm{HU}\), a relative reduction of \(45.8\%\).
\keywords{Sparse-view CT reconstruction \and Dual-domain learning \and Neural operators \and Filtered backprojection}
\end{abstract}

\section{Introduction}
\label{sec:introduction}
Sparse-view computed tomography (CT) lowers radiation dose and shortens scan time by collecting projections from fewer view angles, but angular undersampling renders the inverse Radon problem ill-posed and introduces severe streak artifacts that obscure fine anatomical structures~\cite{kak}. Applying a single deep reconstruction model across varied clinical scanning protocols poses a further challenge: scanning geometries differ in projection angles \(\Theta\), detector bin count \(D\), and detector pitch \(\Delta_s\), whereas target images differ in physical field of view (FOV) \(L_x\times L_y\) and reconstruction matrix size \(H\times W\). Because each image point \(\mathbf{x}\) traces a sinusoidal trajectory \(s(\theta)=\mathbf{x}^{\top}\mathbf{n}_\theta\) in the sinogram domain, altering either the scanning protocol or the image grid shifts the spatial correspondence between pixel centers and detector bins.

Classical filtered backprojection (FBP) adapts naturally to arbitrary scanning geometries by analytically updating ray intersections and angular integration weights, yet leaves prominent streaking artifacts under sparse angular sampling~\cite{kak}. Deep learning approaches operating in the image, sinogram, or dual domains effectively suppress streak artifacts by learning anatomical and projection priors~\cite{han,jin,lee,drone,dudotrans,lama}, but their learned filters remain tied to a fixed sampling grid and degrade when scanning parameters or image resolutions change. Neural operators mitigate grid dependence by learning mappings between continuous function spaces~\cite{kovachki,fno}. Recently, the Computed Tomography Neural Operator (\ctop{})~\cite{cto} enabled sparse-view CT reconstruction across multiple view counts and image resolutions. Nevertheless, \ctop{} reduces its internal sinogram features to a single-channel sinogram estimate before applying a fixed analytic backprojection operator. Compressing multichannel sinogram representations into a scalar sinogram prior to backprojection restricts the transfer of local contextual cues from the projection domain to the image domain. Moreover, defining local detector neighborhoods by a fixed number of discrete bins ties their physical width to the detector pitch \(\Delta_s\), impairing generalization when \(\Delta_s\) and the FOV change simultaneously.

To overcome these limitations, we propose \nr{}, a three-stage neural operator that incorporates continuous operator learning conditioned on scanning geometry directly into backprojection. Our main contributions are summarized as follows:
\begin{itemize}
  \item \textbf{Multi-geometry dual-domain neural operator:} We formulate multi-geometry sparse-view CT reconstruction as a three-stage neural operator conditioned on a shared, dimensionless representation of the physical scanning geometry that is independent of the target matrix dimensions \(H\) and \(W\).
  \item \textbf{Learnable multichannel backprojection:} We alleviate the scalar sinogram bottleneck between domains by pairing analytic scalar backprojection with a low-rank integral kernel that aggregates multichannel sinogram features over a fixed physical detector interval, ensuring exact consistency across reconstruction grids.
  \item \textbf{Zero-shot generalization to unseen scanning geometries:} Trained jointly once across three datasets with distinct scanning geometries, \nr{} outperforms FBP and \ctop{} on all training protocols and achieves a \(5.23\,\mathrm{dB}\) improvement in peak signal-to-noise ratio (PSNR) together with a \(45.8\%\) reduction in root mean square error (RMSE) on unseen DeepLesion data under an untested scanning geometry without fine-tuning.
\end{itemize}

\section{Related Work}
\label{sec:related}
\subsubsection{Deep learning for sparse-view CT reconstruction.}
Learned sparse-view CT reconstruction methods suppress undersampling artifacts in the image domain, the sinogram domain, or both. Image-domain networks such as FBPConvNet~\cite{jin} and Framing U-Net~\cite{han} predict residual artifact corrections from an initial FBP image, whereas networks in the sinogram domain restore missing projection views prior to analytic reconstruction~\cite{lee}. Dual-domain frameworks, including DRONE~\cite{drone}, DDANet~\cite{ddanet}, DuDoTrans~\cite{dudotrans}, and unrolled variational methods such as LAMA~\cite{lama}, jointly refine sinograms and reconstructed images, while recent volumetric approaches leverage explicit three-dimensional Gaussian representations for sparse-view cone-beam CT~\cite{difgaussian}. Despite strong performance under a fixed protocol, conventional dual-domain networks rely on discretized grid convolutions and pass only a single-channel sinogram through a fixed backprojection layer, limiting generalization across protocols and feature propagation across domains.

\subsubsection{Neural operators for inverse problems in imaging.}
Neural operators parameterize mappings between function spaces that remain invariant to grid discretization~\cite{kovachki}, with Fourier neural operators modeling long-range spatial dependencies through spectral multiplication~\cite{fno}. In tomographic imaging, \ctop{}~\cite{cto} integrates discrete and continuous convolutions across spatial and spectral sinogram branches within an unrolled reconstruction network. Although \ctop{} accommodates varying view counts and image matrix sizes within each domain, its sinogram branches collapse into a scalar projection estimate before a fixed analytic backprojection step. By contrast, \nr{} models backprojection itself as a learnable multichannel integral operator conditioned on the scanning geometry.

\subsubsection{Learnable filtering and backprojection.}
Several studies incorporate trainable parameters directly into analytic reconstruction pipelines. iRadonMAP~\cite{iradonmap} learns filtering and sinusoidal backprojection weights on a fixed acquisition grid, whereas LInFBP~\cite{lin} predicts local basis coefficients to continuously interpolate scalar filtered projections during backprojection. Unlike these scalar inversion schemes, \nr{} parameterizes a signed local integral kernel over \emph{multichannel} sinogram features in physical detector coordinates, operating in parallel with analytic scalar backprojection and an angular coverage map for subsequent image-domain refinement.

\section{Method}
\label{sec:method}
Let \(\mu:\mathbb{R}^2\to\mathbb{R}\) denote the spatial distribution of linear attenuation coefficients within a two-dimensional CT slice. Under parallel-beam scanning geometry, a projection angle \(\theta\in[0,\pi)\) and signed detector position \(s\in\mathbb{R}\) define an X-ray path whose line integral is given by the two-dimensional Radon transform~\cite{kak}:
\begin{equation}
  p(\theta,s)=(\mathcal{R}\mu)(\theta,s)
  =\int_{\mathbb{R}^2}\mu(\mathbf{x})\,
  \delta_{\rm D}\!\left(s-\mathbf{x}^{\top}\mathbf{n}_\theta\right)\mathrm{d}\mathbf{x},
  \label{eq:radon}
\end{equation}
where \(\mathbf{x}=(x,y)^{\top}\) is a Cartesian coordinate in the image plane, \(\mathbf{n}_\theta=(\cos\theta,\sin\theta)^{\top}\) is the unit normal vector of the ray, and \(\delta_{\rm D}\) denotes the Dirac delta distribution. Acquiring projections at \(V\) view angles \(\Theta=(\theta_i)_{i=0}^{V-1}\) across \(D\) detector bins with pitch \(\Delta_s\) yields the measured sinogram \(P\in\mathbb{R}^{V\times D}\), which is linearly rescaled to the normalized sinogram \(Y\in\mathbb{R}^{V\times D}\). Given a target physical FOV of \(L_x\times L_y\) and an image matrix of \(H\times W\) pixels, we represent the complete scanning and reconstruction specification by \(g=(\Theta,D,\Delta_s,L_x,L_y,H,W)\).

\begin{figure}[!t]
  \centering
  \includegraphics[width=\linewidth]{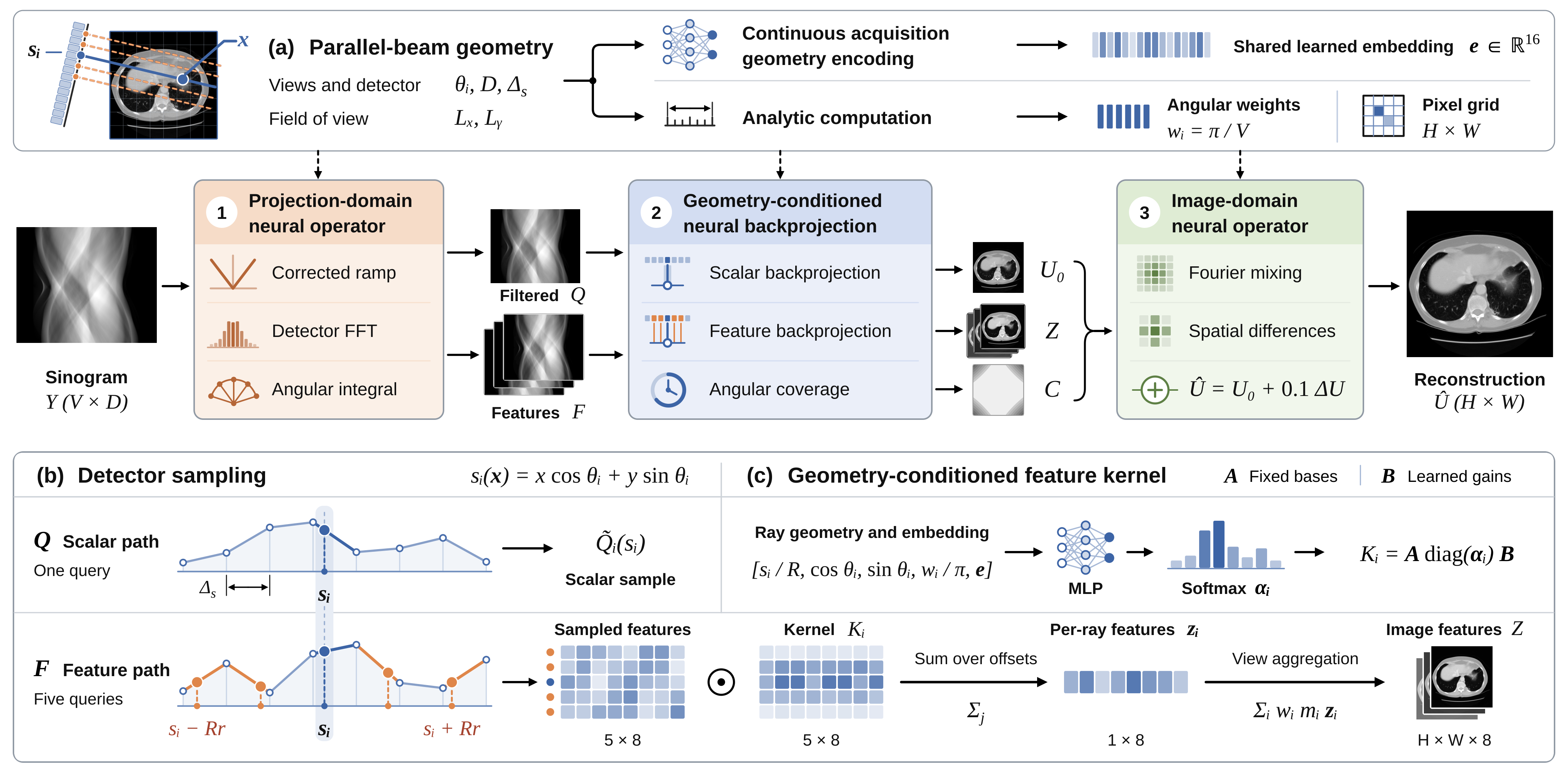}
  \caption{Architecture of \nr{} and its geometry-conditioned neural backprojection. \textbf{(a)}~The scanning geometry \(g\) defines physical ray coordinates and angular quadrature weights, while a shared encoder extracts the continuous geometry embedding \(\mathbf{e}\) to condition all three stages. \textbf{(b)}~For each pixel \(\mathbf{x}\) and view \(\theta_i\), the scalar path interpolates \(Q\) at \(s_i(\mathbf{x})\), whereas the feature path queries \(F\) across the physical interval \([s_i-Rr,\,s_i+Rr]\). \textbf{(c)}~Local ray geometry and \(\mathbf{e}\) determine basis mixture weights \(\vct{\alpha}_i\) for the low-rank kernel \(K_i=A\operatorname{diag}(\vct{\alpha}_i)B\), aggregating view features into \(Z\) for Stage~3 residual refinement of \(U_0\) into \(\widehat{U}\).}
  \label{fig:net}
\end{figure}

To reconstruct images across diverse protocols using a single set of shared parameters \(\phi=(\phi_g,\phi_1,\phi_2,\phi_3)\), we formulate \nr{} in continuous physical coordinates rather than fixed array indices. As illustrated in Fig.~\ref{fig:net}, the overall operator \(\widehat{U}=\mathcal{G}_\phi(Y;g)\in\mathbb{R}^{H\times W}\) consists of a shared geometry encoder \(\mathcal{E}_{\phi_g}\) and three sequential stages:
\begin{equation}
  (Q,F)=\mathcal{P}_{\phi_1}(Y;g),\;\;
  (U_0,Z,C)=\mathcal{B}_{\phi_2}(Q,F;g),\;\;
  \widehat{U}=U_0+\rho_{\rm res}\,\mathcal{I}_{\phi_3}(U_0,Z,C;g).
  \label{eq:pipeline}
\end{equation}
First, the projection-domain neural operator \(\mathcal{P}_{\phi_1}\) maps the input sinogram to filtered projections \(Q\in\mathbb{R}^{V\times D}\) and multichannel sinogram features \(F\in\mathbb{R}^{V\times D\times C_F}\). Second, the geometry-conditioned neural backprojection operator \(\mathcal{B}_{\phi_2}\) projects both representations onto physical pixel locations, producing an initial backprojected image \(U_0\in\mathbb{R}^{H\times W}\), backprojected image features \(Z\in\mathbb{R}^{H\times W\times C_F}\), and a pixelwise angular coverage map \(C\in\mathbb{R}^{H\times W}\). Third, the image-domain neural operator \(\mathcal{I}_{\phi_3}\) estimates a residual image \(\Delta U=\mathcal{I}_{\phi_3}(U_0,Z,C;g)\) weighted by \(\rho_{\rm res}>0\) to obtain the final reconstruction \(\widehat{U}\).

\subsection{Continuous Acquisition Geometry Encoding}
\label{sec:encoding}
We place the spatial origin at the center of the FOV, measure all lengths in millimeters, and define horizontal and vertical pixel spacings \(h_x=L_x/W\) and \(h_y=L_y/H\). For detector bin \(d\in\{0,\dots,D-1\}\), image row \(a\in\{0,\dots,H-1\}\), and column \(b\in\{0,\dots,W-1\}\), the physical coordinates of the bin and pixel centers are
\begin{equation}
  s_d^{\rm det}=\!\left(d-\tfrac{D-1}{2}\right)\Delta_s,\quad
  x_b=\!\left(b-\tfrac{W-1}{2}\right)h_x,\quad
  y_a=\!\left(\tfrac{H-1}{2}-a\right)h_y.
  \label{eq:coords}
\end{equation}
To approximate continuous angular integrals over \([0,\pi)\) from discrete views, periodic trapezoidal quadrature assigns each view angle the weight \(w_i=(d_{i-1}^\theta+d_i^\theta)/2\) from cyclic angular intervals \(d_i^\theta=\theta_{i+1}-\theta_i\) with \(\theta_V=\theta_0+\pi\), satisfying \(\sum_{i=0}^{V-1}w_i=\pi\) and reducing to \(w_i=\pi/V\) for uniformly spaced views. Let \(S=(D-1)\Delta_s/2\) denote the maximum detector offset, \(R=\sqrt{L_x^2+L_y^2}/2\) the half diagonal of the FOV, \(\Omega=\pi\) the angular scan range, and \(\bar{d}^\theta\) and \(d_{\max}^\theta\) the mean and maximum angular intervals. A shared multilayer perceptron (MLP) \(\mathcal{E}_{\phi_g}\) maps seven dimensionless geometric ratios normalized by \(R\) and \(\pi\) to a global geometry embedding \(\mathbf{e}\):
\begin{equation}
  \mathbf{e}=\mathcal{E}_{\phi_g}\!\left(
  \frac{\Delta_s}{R},\frac{S}{R},\frac{\Omega}{\pi},
  \frac{\bar{d}^\theta}{\pi},\frac{d_{\max}^\theta}{\pi},
  \frac{L_x}{2R},\frac{L_y}{2R}\right)\in\mathbb{R}^{16}.
  \label{eq:embedding}
\end{equation}
Because all seven descriptors in~\eqref{eq:embedding} represent dimensionless physical ratios, \(\mathbf{e}\) is completely invariant to the target matrix size \((H,W)\), which enters the reconstruction solely through the pixel center coordinates in~\eqref{eq:coords} and the pixel spacings in Stage~3.

\subsection{Stage 1: Projection-Domain Neural Operator}
\label{sec:projection}
Stage~1 processes the measured sinogram on its native \(V\times D\) sampling grid through adaptive ramp filtering followed by four residual operator blocks combining detector Fourier mixing with local angular integration.

\subsubsection{Adaptive ramp filtering.}
Recovering the unnormalized sinogram \(P\) from \(Y\), we pad each projection profile with zeros along the detector array to prevent circular convolution aliasing and apply a one-dimensional fast Fourier transform (FFT). At spatial frequency \(\nu\) in cycles per millimeter, the classical ramp filter \(2|\nu|\) is adjusted by a bounded spectral gain normalized by the detector Nyquist frequency \(1/(2\Delta_s)\):
\begin{equation}
  H_g(\nu)=2|\nu|\left[1+\rho_r\tanh f_r\!\left(2\Delta_s|\nu|,\mathbf{e}\right)\right],
  \label{eq:ramp}
\end{equation}
where \(f_r\) is an MLP with output weights initialized to zero and \(\rho_r\in(0,1)\) bounds the relative frequency response adjustment. Initializing \(f_r\) to zero ensures that training starts from exact analytic ramp filtering before learning frequency corrections adapted to the scanning protocol. Applying the inverse FFT and cropping back to \(D\) bins yields the initial filtered sinogram \(Q^0\in\mathbb{R}^{V\times D}\).

\subsubsection{Detector spectral mixing and local angular integration.}
A pointwise linear layer projects the concatenation of \(Y\), \(Q^0\), normalized detector coordinate \(s_d^{\rm det}/S\), periodic angular encoding \((\cos 2\theta_i,\sin 2\theta_i)\), and \(\mathbf{e}\) to an initial feature map \(X_0\). Four residual operator blocks then extract joint detector and angular representations. In each block, a spectral branch \(\mathcal{S}_s\) applies reflection padding along the detector axis and mixes channels across retained low-frequency Fourier modes, while a local angular branch \(\mathcal{T}_\theta\) integrates across five adjacent views \(\ell\in\{-2,\dots,2\}\). Decomposing \(i+\ell=j_\ell+q_\ell V\) into integer quotient \(q_\ell\in\mathbb{Z}\) and view index \(0\le j_\ell<V\) with signed angular distance \(\eta_{i\ell}=(\theta_{j_\ell}+q_\ell\pi-\theta_i)/\pi\), we preserve the conjugate ray symmetry of parallel-beam projections \(p(\theta+\pi,s)=p(\theta,-s)\) via
\begin{equation}
  (\mathcal{T}_\theta X)_i(s)=
  \sum_{\ell=-2}^{2}w_{j_\ell}\,k_\theta(\eta_{i\ell})
  \odot X_{j_\ell}\!\left((-1)^{q_\ell}s\right),
  \label{eq:angular}
\end{equation}
where \(k_\theta\) is a continuous kernel MLP and \(\odot\) denotes elementwise multiplication. Summing \(\mathcal{S}_s\), \(\mathcal{T}_\theta\), and a pointwise linear transformation \(W_p\) yields the residual block update
\begin{equation}
  X^+=X+\rho\,\operatorname{GELU}\!\left(
  \Phi_{\mathbf{e}}\!\left(\mathcal{S}_s X+\mathcal{T}_\theta X+W_p X\right)\right),
  \label{eq:pblock}
\end{equation}
where \(\rho>0\) is a residual scaling factor and \(\Phi_{\mathbf{e}}(M)=\big(1+\rho_m\tanh\gamma(\mathbf{e})\big)\odot M+\rho_m\tanh\beta(\mathbf{e})\) applies bounded affine feature modulation with amplitude \(\rho_m\in(0,1)\) and learned linear maps \(\gamma(\mathbf{e})\) and \(\beta(\mathbf{e})\). From the fourth block output \(X_4\), two pointwise linear layers \(W_Q\) and \(W_F\) generate the refined filtered projections \(Q=Q^0+\rho W_Q X_4\) and the multichannel sinogram features \(F=W_F X_4\in\mathbb{R}^{V\times D\times C_F}\).

\subsection{Stage 2: Geometry-Conditioned Neural Backprojection}
\label{sec:bp}
Stage~2 constitutes the core contribution of \nr{}, formulating backprojection as a continuous operator with two parallel paths that map both scalar filtered projections and multichannel sinogram features onto arbitrary physical points \(\mathbf{x}=(x,y)^{\top}\). At view angle \(\theta_i\), the ray passing through \(\mathbf{x}\) intersects the detector at \(s_i(\mathbf{x})=\mathbf{x}^{\top}\mathbf{n}_{\theta_i}\), with detector visibility indicator \(m_i(\mathbf{x})=\mathbf{1}_{\{|s_i(\mathbf{x})|\le S\}}\). Let \(\widetilde{Q}_i(s)\) and \(\widetilde{F}_{ic}(s)\) denote continuous one-dimensional linear interpolants of view \(i\) of \(Q\) and channel \(c\) of \(F\) in physical detector coordinates, set to zero outside \([-S,S]\).

\subsubsection{Analytic scalar backprojection.}
To provide a physically consistent initial reconstruction without requiring an external FBP solver, the scalar path evaluates \(\widetilde{Q}_i\) along the exact ray coordinate \(s_i(\mathbf{x})\) and integrates across visible views:
\begin{equation}
  U_0(\mathbf{x})=\mathcal{N}\!\left(\frac{1}{2}\sum_{i=0}^{V-1}w_i m_i(\mathbf{x})\,\widetilde{Q}_i\!\left(s_i(\mathbf{x})\right)\right),
  \label{eq:scalar}
\end{equation}
where the factor \(1/2\) accounts for the factor of \(2\) in~\eqref{eq:ramp} and \(\mathcal{N}\) converts linear attenuation coefficients into normalized CT numbers.

\subsubsection{Multichannel feature backprojection over physical neighborhoods.}
Pointwise sampling at \(s_i(\mathbf{x})\) alone discards informative sinogram variations in the neighborhood of each ray. Because a fixed count of discrete detector bins corresponds to a physical width proportional to \(\Delta_s\), we instead integrate multichannel sinogram features over a fixed physical detector window \([s_i-rR,\,s_i+rR]\) parameterized by normalized offset \(\delta\in[-r,r]\):
\begin{equation}
  t_{ic}(\mathbf{x})=\int_{-r}^{r}\kappa_{ic}(\delta\mid\mathbf{x},g)\,
  \widetilde{F}_{ic}\!\left(s_i(\mathbf{x})+R\delta\right)\mathrm{d}\delta.
  \label{eq:local}
\end{equation}
For a fixed FOV, reducing the detector pitch \(\Delta_s\) automatically samples across more detector bins while maintaining a constant physical receptive width \(2rR\). We represent the continuous integration kernel \(\kappa_{ic}\) as a linear combination of \(K\) normalized Gaussian basis functions \(\{G_k(\delta)\}_{k=1}^{K}\) uniformly spaced over \([-0.8r,0.8r]\). A shared MLP \(f_b\) maps local ray coordinates, view orientation, quadrature weight, and \(\mathbf{e}\) to nonnegative basis mixture weights \(\vct{\alpha}_i(\mathbf{x})\), which are combined with learned signed channel gains \(B\in\mathbb{R}^{K\times C_F}\):
\begin{align}
  \vct{\alpha}_i(\mathbf{x})&=\operatorname{softmax} f_b\!\left(
  \frac{s_i(\mathbf{x})}{R},\cos\theta_i,\sin\theta_i,\frac{w_i}{\pi},\mathbf{e}\right), \nonumber\\
  \kappa_{ic}(\delta\mid\mathbf{x},g)&=\sum_{k=1}^{K}\alpha_{ik}(\mathbf{x})B_{kc}\frac{G_k(\delta)}{d_k}.
  \label{eq:kernel}
\end{align}
Approximating~\eqref{eq:local} by trapezoidal quadrature at \(M\) uniformly spaced offsets \(\delta_j\in[-r,r]\) with weights \(\tau_j\) and normalization constants \(d_k=\sum_{j=0}^{M-1}\tau_j G_k(\delta_j)\) defines a fixed basis matrix \(A\in\mathbb{R}^{M\times K}\) with entries \(A_{jk}=\tau_j G_k(\delta_j)/d_k\), whose columns sum to one, and yields the low-rank discrete kernel matrix \(K_i(\mathbf{x})\in\mathbb{R}^{M\times C_F}\):
\begin{equation}
  K_i(\mathbf{x})=A\,\operatorname{diag}\!\left(\vct{\alpha}_i(\mathbf{x})\right)B,\qquad
  z_{ic}(\mathbf{x})=\sum_{j=0}^{M-1}\big(K_i(\mathbf{x})\big)_{jc}\,
  \widetilde{F}_{ic}\!\left(s_i(\mathbf{x})+R\delta_j\right).
  \label{eq:kernel-matrix}
\end{equation}
This low-rank parameterization provides two advantages. First, unconstrained signs in \(B\) enable individual channels to act as either local smoothing or bandpass edge filters while sharing a compact basis mixture \(\vct{\alpha}_i\) conditioned on geometry. Second, because \(\vct{\alpha}_i\) depends only on ray parameters and \(\mathbf{e}\), all pixels lying along the same projection ray share an identical local aggregation kernel.

\subsubsection{Angular aggregation and grid consistency.}
Integrating the ray feature vectors across views produces the image-domain feature map \(Z\) together with a normalized angular coverage map \(C\in[0,1]\):
\begin{equation}
  Z_c(\mathbf{x})=\sum_{i=0}^{V-1}w_i m_i(\mathbf{x})\,z_{ic}(\mathbf{x}),\qquad
  C(\mathbf{x})=\frac{\sum_{i=0}^{V-1}w_i m_i(\mathbf{x})}{\sum_{i=0}^{V-1}w_i}.
  \label{eq:z}
\end{equation}
The map \(C(\mathbf{x})\) identifies pixels with incomplete angular coverage near the boundary of the FOV where \(C(\mathbf{x})<1\). Formulating Stage~2 entirely in continuous physical coordinates guarantees exact consistency across target image resolutions.

\begin{proposition}[Consistency across reconstruction grids]
\label{prop:consistency}
Given a fixed sinogram \(Y\), scanning parameters \(\Theta\), \(D\), and \(\Delta_s\), physical FOV dimensions \(L_x\) and \(L_y\), and network weights \(\phi\), Stage~2 yields identical outputs \(U_0(\mathbf{x})\), \(Z(\mathbf{x})\), and \(C(\mathbf{x})\) at any physical coordinate \(\mathbf{x}\) shared by two distinct reconstruction matrix sizes \((H_1,W_1)\) and \((H_2,W_2)\).
\end{proposition}
\begin{proof}
From~\eqref{eq:embedding}, the geometry embedding \(\mathbf{e}\) depends solely on \(\Theta\), \(D\), \(\Delta_s\), \(L_x\), and \(L_y\), and is independent of \(H\) and \(W\). Stage~1 operates exclusively on \(Y\) and \(\mathbf{e}\), so \(Q\), \(F\), and their continuous detector interpolants \(\widetilde{Q}_i\) and \(\widetilde{F}_{ic}\) remain unchanged across target grids. Because \(s_i(\mathbf{x})\), \(m_i(\mathbf{x})\), \(w_i\), \(R\), and \(K_i(\mathbf{x})\) in~\eqref{eq:scalar}--\eqref{eq:z} depend only on the physical coordinate \(\mathbf{x}\) and scanning geometry, evaluating~\eqref{eq:scalar} and~\eqref{eq:z} at any common location \(\mathbf{x}\) produces identical values. \qed
\end{proof}

\subsection{Stage 3: Image-Domain Neural Operator and Training Objective}
\label{sec:image}
Stage~3 maps the concatenation of \(U_0(\mathbf{x})\), \(Z(\mathbf{x})\), \(C(\mathbf{x})\), normalized pixel coordinates \(2x/L_x\) and \(2y/L_y\), and \(\mathbf{e}\) through a pointwise linear layer to an initial image feature map \(T_0\). Four residual operator blocks then suppress long-range streak artifacts while restoring fine anatomical edges. Each block combines a global Fourier branch \(\mathcal{S}_{xy}\), which applies replicate padding and mixes channels across retained low-frequency modes of a two-dimensional real FFT~\cite{fno}, with a local spatial finite-difference branch \(\mathcal{D}_h\). Using replicate boundary padding and physical pixel spacings \(h_x\) and \(h_y\), we evaluate centered first-order differences \(D_x T=(T_r-T_l)/(2h_x)\) and \(D_y T=(T_d-T_u)/(2h_y)\) along the horizontal and vertical image axes alongside the discrete Laplacian \(\Delta_h T=(T_r-2T+T_l)/h_x^2+(T_d-2T+T_u)/h_y^2\) from immediate neighbors \(T_l,T_r,T_u,T_d\):
\begin{align}
  \mathcal{D}_h T&=\operatorname{GN}\!\left(W_d\big[T,\,D_x T,\,D_y T,\,\Delta_h T\big]\right), \nonumber\\
  T^+&=T+\rho\,\operatorname{GELU}\!\left(\Phi_{\mathbf{e}}\!\left(\mathcal{S}_{xy}T+\mathcal{D}_h T+W_t T\right)\right),
  \label{eq:iblock}
\end{align}
where \(W_d\) and \(W_t\) are pointwise linear layers, and group normalization (GN) over a single channel group without affine parameters stabilizes derivative magnitudes across different pixel spacings. A final pointwise linear projection \(\Delta U=W_{\rm out}T_4\) supplies the residual correction in~\eqref{eq:pipeline}.

\subsubsection{Joint training objective.}
Given a normalized reference CT image \(U^\star=\mathcal{N}(\mu^\star)\), all parameters \(\phi\) are trained end-to-end by minimizing the composite loss
\begin{equation}
  \mathcal{L}=\mathcal{L}_{\rm rec}+\lambda_{\rm bp}\mathcal{L}_{\rm bp}
  +\lambda_{\rm perc}\mathcal{L}_{\rm perc}+\lambda_{\rm dc}\mathcal{L}_{\rm dc},
  \label{eq:loss}
\end{equation}
with positive scalar weights \(\lambda_{\rm bp}\), \(\lambda_{\rm perc}\), and \(\lambda_{\rm dc}\). Here \(\mathcal{L}_{\rm rec}=\operatorname{MSE}(\widehat{U},U^\star)\) and \(\mathcal{L}_{\rm bp}=\operatorname{MSE}(U_0,U^\star)\) measure the mean squared error (MSE) of the final reconstruction and the initial backprojected image \(U_0\), providing direct supervision in the image domain to Stage~1. The perceptual loss \(\mathcal{L}_{\rm perc}\) averages the mean absolute error (MAE) across intermediate feature maps of a frozen VGG16 network pretrained on ImageNet~\cite{johnson}. Finally, \(\mathcal{L}_{\rm dc}=\frac{1}{7}\operatorname{MAE}\!\left(\mathcal{R}_g\mathcal{N}^{-1}(\widehat{U}),P\right)\) enforces projection data consistency using a discrete forward Radon projector \(\mathcal{R}_g\) matched to the scanning geometry \(g\).

\section{Experiments}
\label{sec:experiments}

\subsection{Datasets, Experimental Protocol, and Implementation Details}
\label{sec:data}
\subsubsection{Datasets and multi-geometry evaluation protocol.}
We evaluate reconstruction performance on four public clinical CT datasets: LDCT~\cite{ldct}, LoDoPaB-CT~\cite{lodopab}, Mayo~\cite{mayo}, and DeepLesion~\cite{deeplesion}. Two-dimensional parallel-beam sinograms were simulated over \([0,\pi)\) with distinct square FOV widths \(L_x=L_y=L\), image matrix dimensions \(H=W=N\), view counts \(V\), and detector arrays, as listed in Table~\ref{tab:geo}. For DeepLesion, every eighth projection from a trajectory of 720 views was subsampled to obtain \(V=90\) sparse views. A single \nr{} model was trained jointly on LDCT, LoDoPaB-CT, and Mayo, and its learned weights were then fixed for testing on unseen test slices from the three training geometries as well as zero-shot evaluation on DeepLesion. Notably, the DeepLesion protocol combines a sparser view count \(V=90\), a finer detector pitch \(\Delta_s=0.500\,\mathrm{mm}\), and a smaller FOV \(L=340\,\mathrm{mm}\), all falling below the corresponding parameter ranges seen during training and thus testing zero-shot generalization without fine-tuning.

\begin{table}[!t]
  \caption{Simulated parallel-beam scanning geometries across the four CT benchmarks. \(N\) denotes image matrix width in pixels, \(L\) square FOV width, \(V\) number of projection views over \([0,\pi)\), \(D\) number of detector bins, and \(\Delta_s\) detector pitch.}
  \label{tab:geo}
  \centering
  \begin{tabular*}{\columnwidth}{@{\extracolsep{\fill}}llrrrrr@{}}
  \toprule
  Dataset & Evaluation setting & \(N\) & \(L\) (mm) & \(V\) & \(D\) & \(\Delta_s\) (mm)\\
  \midrule
  LDCT~\cite{ldct} & Joint training and testing & 512 & 384 & 112 & 1008 & 0.650\\
  LoDoPaB-CT~\cite{lodopab} & Joint training and testing & 362 & 384 & 128 & 1024 & 0.650\\
  Mayo~\cite{mayo} & Joint training and testing & 512 & 380 & 115 & 904 & 0.548\\
  \midrule
  DeepLesion~\cite{deeplesion} & Zero-shot testing & 512 & 340 & 90 & 1024 & 0.500\\
  \bottomrule
  \end{tabular*}
\end{table}

\subsubsection{Implementation details.}
Simulated sinograms are normalized via \(Y=(P+0.1)/7\), and linear attenuation values are mapped to normalized CT numbers via \(\mathcal{N}(\mu)=[1000(\mu/\mu_{\rm w}-1)+1024]/2524\) using the water attenuation coefficient \(\mu_{\rm w}=0.0192\,\mathrm{mm}^{-1}\). The geometry encoder \(\mathcal{E}_{\phi_g}\) uses one hidden layer with 32 GELU units. In Stage~1, each projection profile is padded with zeros along the detector array to at least twice the detector length prior to FFT filtering; \(f_r\) and \(k_\theta\) each contain 32 hidden units with \(\rho_r=0.1\); the four operator blocks use 64 feature channels, retain 48 low-frequency detector Fourier modes, and set \(\rho=\rho_m=0.1\); and the output layers produce \(Q\) alongside \(C_F=8\) sinogram feature channels. In Stage~2, we set \(r=0.006\), \(M=5\) uniform offsets \(\delta_j=\frac{j-2}{2}r\) with trapezoidal weights \((\tau_0,\dots,\tau_4)=(r/2)(1/2,1,1,1,1/2)\), \(K=8\) Gaussian basis functions of standard deviation \(0.3r\) spaced evenly over \([-0.8r,0.8r]\), an MLP \(f_b\) with 16 hidden units, and channel gain matrix \(B\in\mathbb{R}^{8\times 8}\). In Stage~3, four operator blocks process 32 feature channels, retaining two \(24\times 24\) low-frequency mode blocks across nonnegative spatial frequencies of the two-dimensional real FFT with \(\rho_{\rm res}=\rho=0.1\).

The objective weights in~\eqref{eq:loss} are set to \(\lambda_{\rm bp}=0.1\), \(\lambda_{\rm perc}=10^{-3}\), and \(\lambda_{\rm dc}=0.1\). For perceptual supervision, reconstructions are clamped to \([0,1]\), replicated across three channels, and standardized with ImageNet statistics before computing feature MAE at VGG16 layers \(\{3,8,15,22\}\). In the data consistency term, the pixel-driven forward projector \(\mathcal{R}_g\) weights each visible pixel by \(h_x h_y/\Delta_s\) and distributes its ray contribution via linear interpolation across adjacent detector bins. The network is trained end-to-end using RMSprop with a learning rate of \(2\times 10^{-5}\) and momentum of \(0.9\), alternating across the three training datasets with one slice per iteration. During training, backprojection sums are accumulated sequentially in groups of four views to reduce peak memory usage. At inference, reconstruction requires a single forward pass with fixed weights, computing physical coordinates, quadrature weights, and \(\mathbf{e}\) directly from the scanning specification.

\subsubsection{Baseline methods and evaluation metrics.}
We compare \nr{} with classical FBP and a single \ctop{}~\cite{cto} model trained jointly on identical data splits across the three training geometries and evaluated with fixed parameters on all four benchmarks. Quantitative metrics are computed over each full reconstructed slice prior to display windowing: PSNR in dB using a fixed dynamic range of \(3072\,\mathrm{HU}\), structural similarity index measure (SSIM) after linearly rescaling \([-1024,2048]\,\mathrm{HU}\) to \([0,1]\) with an \(11\times 11\) Gaussian window of standard deviation \(1.5\), and RMSE in HU.

\subsection{Quantitative Results}
\label{sec:quantitative}
Table~\ref{tab:results} summarizes the quantitative results across all four datasets. With a single set of shared parameters, \nr{} achieves the highest PSNR and SSIM as well as the lowest RMSE on every dataset, consistently outperforming both FBP and \ctop{}.

\begin{table}[!t]
  \caption{Quantitative comparison on test slices across the three training geometries from LDCT, LoDoPaB-CT, and Mayo, and the unseen DeepLesion geometry. Upward and downward arrows indicate whether higher or lower values represent better reconstruction quality, with best results highlighted in \textbf{bold}.}
  \label{tab:results}
  \centering
  \footnotesize
  \setlength{\tabcolsep}{2.2pt}
  \begin{tabular*}{\columnwidth}{@{\extracolsep{\fill}}lccccccccc@{}}
  \toprule
  & \multicolumn{3}{c}{PSNR (dB) \(\uparrow\)} & \multicolumn{3}{c}{SSIM \(\uparrow\)} & \multicolumn{3}{c}{RMSE (HU) \(\downarrow\)}\\
  \cmidrule(lr){2-4}\cmidrule(lr){5-7}\cmidrule(lr){8-10}
  Dataset & FBP & \ctop{} & \nr{} & FBP & \ctop{} & \nr{} & FBP & \ctop{} & \nr{}\\
  \midrule
  LDCT & 35.62 & 47.03 & \textbf{47.39} & 0.8137 & 0.9855 & \textbf{0.9873} & 51.00 & 13.70 & \textbf{13.17}\\
  LoDoPaB-CT & 34.85 & 42.20 & \textbf{43.10} & 0.8925 & 0.9534 & \textbf{0.9585} & 57.77 & 26.19 & \textbf{24.22}\\
  Mayo & 36.91 & 45.08 & \textbf{47.37} & 0.8440 & 0.9754 & \textbf{0.9882} & 44.53 & 17.28 & \textbf{13.21}\\
  \midrule
  DeepLesion$^\dagger$ & 32.47 & 38.82 & \textbf{44.05} & 0.7228 & 0.9634 & \textbf{0.9684} & 73.60 & 35.96 & \textbf{19.49}\\
  \bottomrule
  \end{tabular*}
  \vspace{2pt}
  {\scriptsize \raggedright $^\dagger$Unseen dataset evaluated directly without fine-tuning under \(V=90\), \(\Delta_s=0.500\,\mathrm{mm}\), and \(L=340\,\mathrm{mm}\).\par}
\end{table}

\subsubsection{Zero-shot generalization to an unseen scanning geometry.}
The largest performance improvement over \ctop{} is observed on DeepLesion, whose view count, detector pitch, and FOV all fall outside the training parameter ranges in Table~\ref{tab:geo}. Without fine-tuning, \nr{} reaches \(44.05\,\mathrm{dB}\) in PSNR compared with \(38.82\,\mathrm{dB}\) for \ctop{}, yielding an improvement of \(5.23\,\mathrm{dB}\). Meanwhile, RMSE drops from \(35.96\,\mathrm{HU}\) to \(19.49\,\mathrm{HU}\), corresponding to a \(45.8\%\) relative error reduction, and SSIM improves from \(0.9634\) to \(0.9684\). These results demonstrate that formulating backprojection and spatial derivatives in physical coordinates preserves quantitative CT accuracy under concurrent changes in scanning geometry.

\subsubsection{Performance across training geometries.}
On the three scanning geometries included in joint training, \nr{} also consistently surpasses \ctop{}. The most pronounced gain among the training protocols occurs on Mayo, which has the finest detector pitch and fewest detector bins: \nr{} improves PSNR by \(2.30\,\mathrm{dB}\) to \(47.37\,\mathrm{dB}\), raises SSIM by \(0.0128\) to \(0.9882\), and lowers RMSE by \(23.6\%\) from \(17.28\,\mathrm{HU}\) to \(13.21\,\mathrm{HU}\). On the \(362\times 362\) LoDoPaB-CT image grid, \nr{} increases PSNR by \(0.90\,\mathrm{dB}\) and reduces RMSE by \(7.5\%\). On LDCT, \nr{} attains \(47.39\,\mathrm{dB}\) in PSNR and \(0.9873\) in SSIM, outperforming the \(47.03\,\mathrm{dB}\) PSNR and \(0.9855\) SSIM of \ctop{}.

\subsection{Qualitative Results and Error Distribution Analysis}
\label{sec:qualitative}
\begin{figure}[!t]
  \centering
  \includegraphics[width=\linewidth]{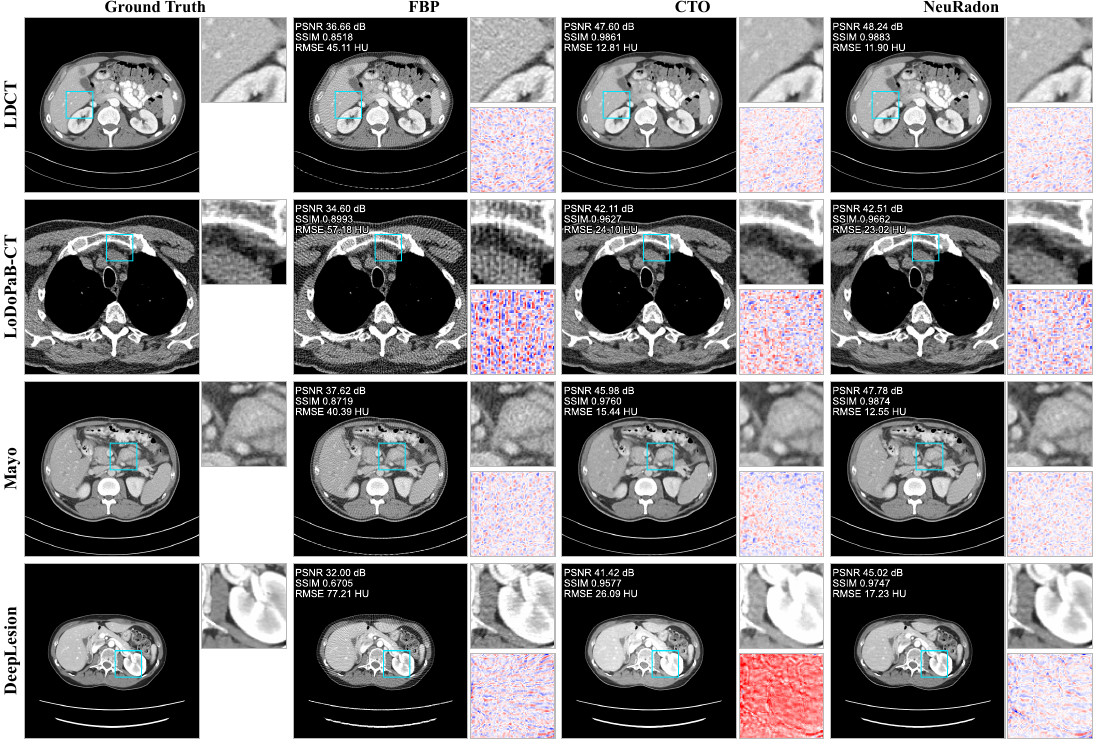}
  \caption{Visual comparison of reconstructed slices displayed in the window \([-160,240]\,\mathrm{HU}\). Upper insets enlarge regions of \(80\times 80\) pixels marked in cyan; lower insets show signed error maps defined as the difference between the reconstruction and the reference image over \([-100,100]\,\mathrm{HU}\) from blue to red. Quantitative metrics are computed over each full slice.}
  \label{fig:comparison}
\end{figure}

Figure~\ref{fig:comparison} displays representative reconstructed slices, magnified regions of interest of \(80\times 80\) pixels, and signed error maps across all four scanning geometries. On LDCT, LoDoPaB-CT, and Mayo, both learned methods remove the severe streaking artifacts present in FBP reconstructions, while \nr{} recovers sharper organ boundaries and subtle low-contrast structures with noticeably lower residual errors.

On the unseen DeepLesion scanning geometry, \nr{} exhibits a clear visual advantage. Although \ctop{} suppresses angular streaking artifacts, it introduces a pronounced positive attenuation bias across the renal parenchyma and surrounding soft tissues, visible as an extensive red region in the error map. In contrast, \nr{} preserves fine anatomical structures while accurately maintaining quantitative CT numbers despite simultaneous reductions in view count, detector pitch, and FOV.

\begin{figure}[!t]
  \centering
  \includegraphics[width=0.92\linewidth]{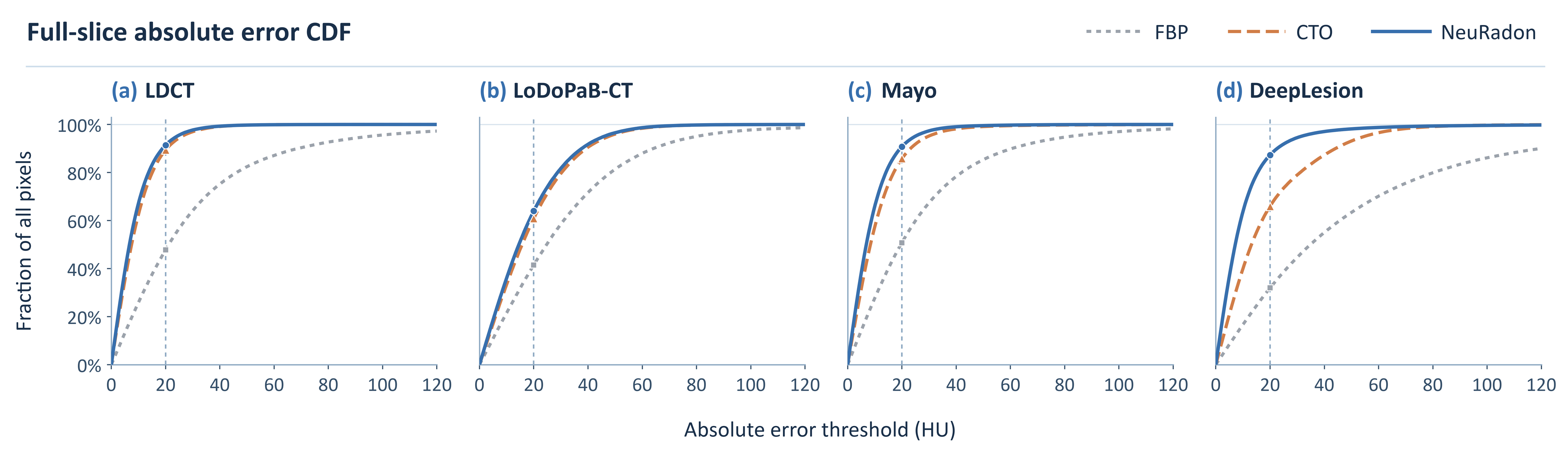}
  \caption{Cumulative distribution functions of pixelwise absolute reconstruction errors across the full slices in Fig.~\ref{fig:comparison}. Vertical dashed lines mark the \(20\,\mathrm{HU}\) error threshold.}
  \label{fig:cdf}
\end{figure}

Figure~\ref{fig:cdf} plots the cumulative distribution functions of pixelwise absolute reconstruction errors over the full slices shown in Fig.~\ref{fig:comparison}. Whereas the curves of \nr{} and \ctop{} remain close across the three training geometries, a substantial gap emerges on DeepLesion: without fine-tuning, \nr{} reconstructs \(87.3\%\) of pixels within \(20\,\mathrm{HU}\) of the reference image, compared with \(65.9\%\) for \ctop{} and \(32.0\%\) for FBP. Furthermore, the 90th percentile of absolute error decreases by nearly half, from \(44.12\,\mathrm{HU}\) with \ctop{} to \(22.62\,\mathrm{HU}\) with \nr{}.

\section{Discussion and Conclusion}
\label{sec:discussion}
\nr{} achieves its largest improvement over \ctop{} on DeepLesion, gaining \(5.23\,\mathrm{dB}\) in PSNR and reducing RMSE by \(45.8\%\) under an unseen scanning geometry whose view count, detector pitch, and FOV all fall outside the training range. Two design principles account for this generalization capability. First, whereas \ctop{} reduces internal sinogram features to a single-channel sinogram before applying a fixed backprojection operator, \nr{} propagates multichannel sinogram features directly through a learned backprojection kernel conditioned on ray geometry alongside the initial backprojected image \(U_0\), transferring local contextual information around each sinusoidal ray trajectory into image space. Second, physical spatial scales are respected across all three stages: Stage~1 weights adjacent views by angular quadrature, Stage~2 integrates over a constant physical detector width \(2rR\) with exact consistency across target grids as established in Proposition~\ref{prop:consistency}, Stage~3 normalizes spatial finite differences by physical pixel spacings \(h_x\) and \(h_y\), and \(\mathbf{e}\) conditions every stage on dimensionless geometric ratios. Maintaining consistent physical units throughout the network prevents the systematic CT number bias observed in \ctop{} when detector pitch and FOV shift concurrently.

Several limitations point to directions for future investigation. First, all evaluated protocols acquire projections uniformly across \([0,\pi)\); extending \nr{} to limited-angle CT with a missing angular wedge warrants further study. Second, the current formulation focuses on two-dimensional parallel-beam geometry; adapting the ray equations, Jacobian weighting factors, and geometric ratios to fan-beam and three-dimensional cone-beam CT is an important next step. Third, our experiments used projections simulated from reconstructed CT volumes; evaluation on raw clinical sinogram measurements is required to assess robustness against photon noise, beam hardening, scatter, and geometric calibration errors.

In conclusion, we presented \nr{}, a three-stage neural operator for sparse-view CT reconstruction that extends operator learning directly to backprojection. By combining a shared dimensionless encoding of scanning geometry, analytic scalar backprojection, and learnable multichannel backprojection over local physical detector neighborhoods, a single jointly trained model outperforms FBP and \ctop{} across diverse scanning protocols and generalizes reliably to an unseen geometry without fine-tuning.

\bibliographystyle{splncs04}
\bibliography{references}
\end{document}